\documentclass[journal]{IEEEtran}

\usepackage{amsmath,amsfonts,amssymb}
\usepackage{graphicx}
\usepackage{booktabs}
\usepackage{array}
\usepackage{cite}
\usepackage{url}
\usepackage{xcolor}

\usepackage{hyperref}
 
\hypersetup{
  colorlinks=true,
  citecolor=blue,
  linkcolor=blue,
  urlcolor=blue
}
\usepackage{graphicx}
\usepackage{subcaption}

\usepackage{array}
\usepackage{booktabs}
\usepackage{caption}

\begin{document}

\bstctlcite{IEEEexample:BSTcontrol}

\title{Large Multimodal Model-Empowered Low-Altitude UAV Communications: Architecture, Enabling Technologies, Applications, and Challenges}

\author{
  Jiayang Wan, 
  Yafei Wang, 
  Zheng Lin,
  Wenjin Wang, \IEEEmembership{Member, IEEE}, 

  Shi Jin, \IEEEmembership{Fellow, IEEE},
	  Tony Q. S. Quek, \IEEEmembership{Fellow, IEEE},
 Bjorn Ottersten, \IEEEmembership{Fellow, IEEE}%

    \thanks{
		 Jiayang Wan, Yafei Wang, and Wenjin Wang are with the National Mobile Communications Research
		Laboratory, Southeast University, Nanjing 210096, China, and also
		with Purple Mountain Laboratories, Nanjing 211100, China (e-mail:
        \{jywan, wangyf, wangwj\}@seu.edu.cn).} 
        	 \thanks{
        Z. Lin is with the Interdisciplinary Centre for Security, Reliability and Trust (SnT), University of Luxembourg, L-1855 Luxembourg, Luxembourg (e-mail: zhenglin@ieee.org).} 
                \thanks{
S. Jin is with the National Mobile Communications Research Laboratory, Southeast University, Nanjing 210096, China (e-mail:
 jinshi@seu.edu.cn).}
      \thanks{
      	Tony Q. S. Quek is with the Information Systems Technology and Design Pillar, Singapore University of Technology and Design, Singapore 487372, and also with the Yonsei Frontier Laboratory, Yonsei University, Seoul 03722, South Korea (e-mail: tonyquek@sutd.edu.sg).}  
  \thanks{
        Bjorn Ottersten is with the Interdisciplinary Centre for Security, Reliability
and Trust (SnT), University of Luxembourg, 1855 Luxembourg, Luxembourg
(e-mail: bjorn.ottersten@uni.lu).
} 
}

\maketitle






\begin{abstract}
In sixth-generation (6G) networks, integrating foundation models (FMs) with wireless edge computing opens new avenues for distributed air-ground collaborative inference in low-altitude uncrewed aerial vehicle (UAV) communications.
However, few studies have systematically explored how to exploit multimodal observations from the fixed viewpoints of base stations (BSs) and the moving viewpoints of UAVs, independently or jointly, to support diverse communication tasks.
To address this gap, we propose a unified large multimodal model (LMM)-empowered architecture for low-altitude UAV communications that supports BS-side sensing, UAV-side sensing, and joint air-ground sensing.
The proposed architecture incorporates wireless propagation knowledge, scenario descriptions, and task requirements into task-specific prompts that guide the LMM in fusing environmental observations, UAV motion information, and wireless measurements to establish associations between multimodal observations and wireless propagation.
We systematically examine five key enabling technologies for the practical deployment of the proposed architecture, focusing on the challenges they address, their implementation mechanisms, and their potential benefits.
Building on this architecture, we develop tailored schemes for six representative communication tasks and illustrate how LMM predictions can benefit estimation, optimization, and decision-making in communication systems.
We further conduct a simulation study on low-altitude channel estimation.
Simulation results demonstrate that vision-aided LMM schemes outperform the considered baselines and that joint air-ground sensing further improves channel estimation accuracy over single-sided sensing.
Finally, we discuss key challenges concerning consistency, reliability, generalizability, and deployment feasibility and outline future research directions.
\end{abstract}

\vspace{-2mm}



\vspace{-3mm}
\section{Introduction}

\IEEEPARstart{T}{he} integration of foundation models (FMs) with wireless edge computing opens new avenues for distributed intelligence and collaborative inference in sixth-generation (6G) networks \cite{lin2025pushing}.
The widespread use of uncrewed aerial vehicles (UAVs) for package delivery, infrastructure inspection, and emergency response places increasingly stringent requirements on the transmission efficiency and reliability of air-ground communications~\cite{zeng2016wireless,wan2026ckm,wan2026qos}.
For example, a UAV may abruptly lose line-of-sight (LoS) connectivity with its serving base station (BS) as it rounds the corner of a building.
Low-altitude communication systems must therefore accurately and reliably characterize the wireless propagation environment, estimate the current channel state, and predict changes in propagation conditions along the flight path.

To this end, the cross-modal understanding and reasoning capabilities of large multimodal models (LMMs) can be leveraged to establish associations between environmental observations and wireless measurements~\cite{wu2023multimodal}.
BS-side sensors continuously monitor the environment from a fixed viewpoint, while onboard sensors observe the scene ahead from a moving viewpoint, providing complementary observations beyond the BS's field of view~\cite{su2026airground}.
Guided by wireless propagation knowledge and task-specific prompts, LMMs can incorporate UAV motion information to extract propagation information relevant to communication tasks.
For example, an LMM can combine images, depth maps, and node positions to identify candidate reflecting surfaces, predict changes in propagation path visibility, and forecast link quality.

\begin{figure*}[t]
    \centering
    \includegraphics[width=\textwidth]
    {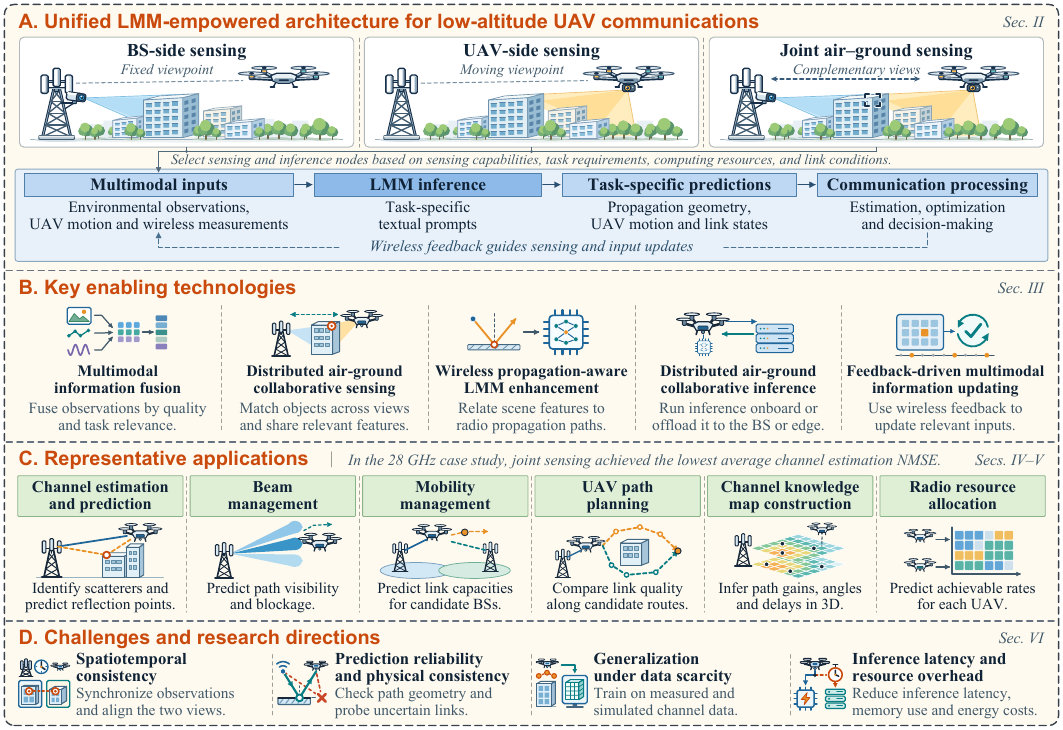}
    \captionsetup{
        justification=raggedright,
        singlelinecheck=false
    }
\caption{Overview of LMM-empowered low-altitude UAV 
communications, including the proposed system architecture, 
key enabling technologies, representative applications, 
deployment challenges, and future research directions.}
\label{fig:overview}
\end{figure*}

\vspace{-2mm}
\subsection{Related Works and Limitations}

Recent studies have explored the application of LMMs to wireless communication systems~\cite{yang2025taskoriented,zeng2026panolamp}.
The task-oriented autonomous communication framework proposed in~\cite{yang2025taskoriented} integrates multimodal sensing, model adaptation, task execution, and state feedback.
\cite{zeng2026panolamp} exploits panoramic red-green-blue plus depth (RGB-D) images acquired by a UAV and a ground vehicle to predict multipath parameters but focuses primarily on this dual-ended sensing configuration.
In practice, sensor configurations and sensing coverage limit the environmental information available from either side alone.
Further investigation is therefore needed to determine how a unified architecture can exploit multimodal observations from the BS's fixed viewpoint and the UAV's moving viewpoint, either independently or jointly, and flexibly select sensing and inference nodes based on available computing and transmission resources.

In addition, \cite{li2024llavanextinterleave} supports multiview scene understanding through a unified interleaved image-text input format, while the framework in~\cite{zhang2026multimodalmoe} dynamically adjusts multimodal fusion weights according to information quality.
However, even when an LMM recognizes the same building from different viewpoints, it may fail to determine whether the BS and the UAV observe the same reflecting surface.
Assessing the viability of a reflected path further requires accounting for node positions, the law of reflection, and path visibility, as well as validating the predictions against wireless measurements.
Meanwhile, time-varying air-ground link conditions and limited onboard computing resources constrain information sharing, model deployment, and information updating.
The implementation mechanisms, interdependencies, and applicability of these technologies under different sensing configurations therefore warrant systematic investigation.

LMMs have been applied to channel estimation~\cite{kim2025lmmce}, beam management~\cite{kim2026lmmbm}, and mobility management~\cite{jeong2026lmmemm}.
In UAV communications, LMMs can predict propagation geometry to facilitate channel reconstruction from limited pilot observations~\cite{wan2026seeingchannelpositionattitudeaware} and extract environmental features from images for jamming detection~\cite{chen2026uavjamming}.
However, existing studies primarily focus on specific communication tasks, and a systematic overview of LMM applications and their potential benefits in low-altitude communications is still lacking.
A unified framework is therefore needed to elucidate how LMMs exploit multimodal environmental observations to support estimation, optimization, and decision-making across diverse communication tasks and to assess the impact of different sensing configurations on communication performance.

However, the practical application of LMMs in low-altitude UAV communications faces several challenges.
Changes in UAV position and attitude complicate the accurate association of multimodal observations acquired from the different viewpoints of the BS and the UAV.
Moreover, LMM predictions may be inconsistent with the physical principles of wireless propagation, potentially compromising estimation and decision-making in communication systems.
Given the scarcity of multimodal communication data, how well LMMs generalize across propagation environments and communication tasks remains an open question.
Furthermore, although LMMs can improve channel estimation accuracy, these gains come at the cost of increased inference latency and memory usage~\cite{kim2025lmmce}.
A systematic investigation is therefore needed to identify the key factors limiting the practical application of LMMs, explore potential solutions, and outline future research directions.

\vspace{-2mm}
\subsection{Contributions}

As illustrated in Fig.~\ref{fig:overview}, the main contributions of this paper are summarized as follows.

\begin{itemize}

\item We propose a unified LMM-empowered architecture for low-altitude UAV communications that supports BS-side, UAV-side, and joint air-ground sensing.
The architecture incorporates wireless propagation knowledge, scenario descriptions, and task requirements into prompts that guide the LMM in selectively fusing environmental observations, UAV motion information, and wireless measurements to establish associations between multimodal observations and wireless propagation.

\item We identify five key enabling technologies for the practical deployment of the proposed architecture and systematically analyze the challenges they address, their implementation mechanisms, and their potential benefits.

\item We develop tailored schemes for six representative tasks in low-altitude UAV communications and illustrate how LMMs leverage multimodal information to support estimation, optimization, and decision-making.
Simulation results for low-altitude channel estimation demonstrate that vision-aided LMM schemes generally outperform the baselines and that joint air-ground sensing further improves estimation accuracy.

    \item We examine the key challenges of applying LMMs to low-altitude UAV communications from four perspectives, namely, consistency, reliability, generalizability, and deployment feasibility. We further outline future research directions and provide recommendations for addressing these challenges.

\end{itemize}

\begin{figure*}[t]
    \centering
    \includegraphics[width=\textwidth]
    {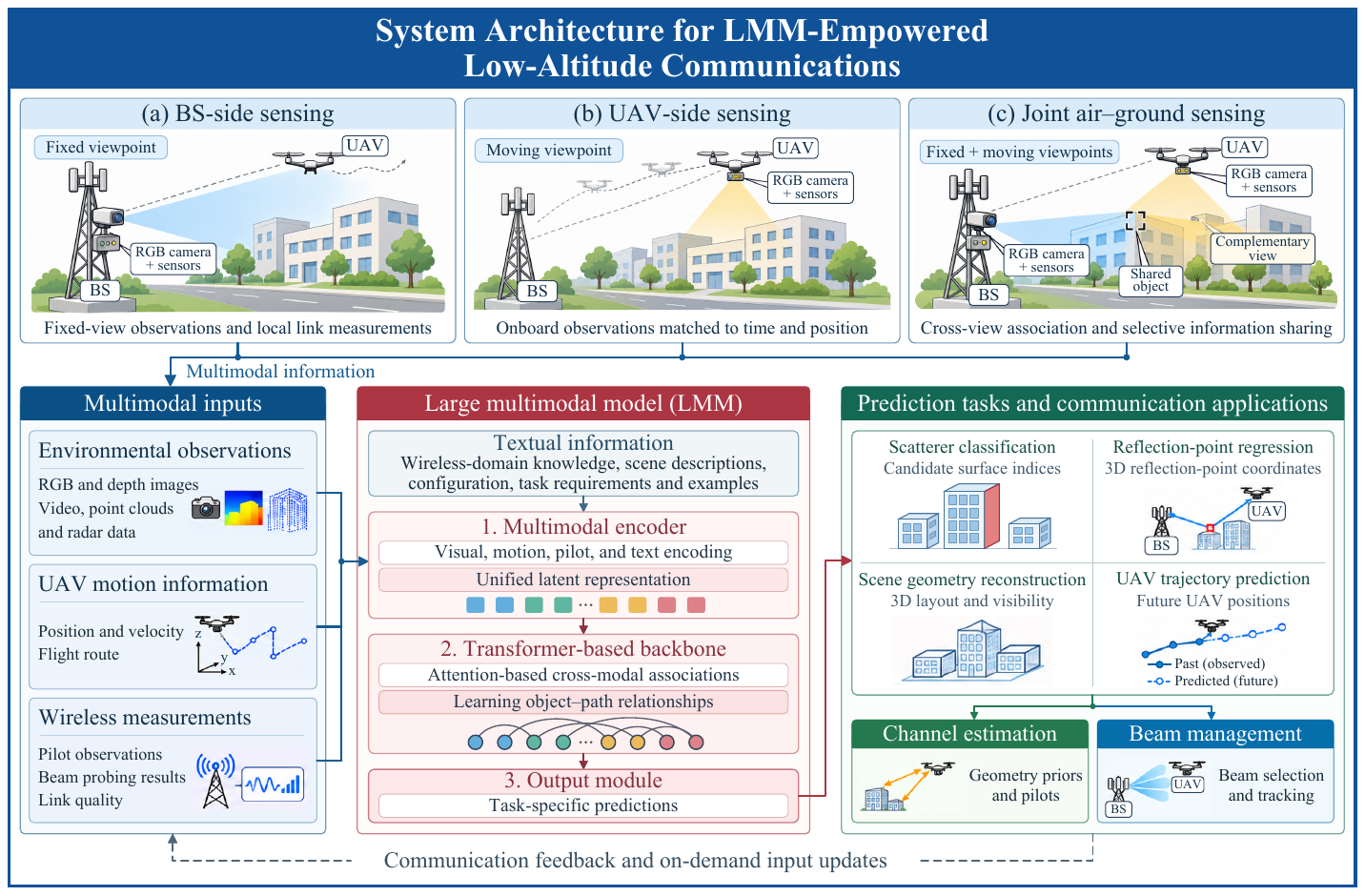}
    \captionsetup{
        justification=raggedright,
        singlelinecheck=false
    }
    \caption{Proposed LMM-empowered architecture for
    low-altitude UAV communications supporting BS-side,
    UAV-side, and joint air-ground sensing.}
    \label{fig:1}
\end{figure*}

\vspace{-2mm}
\section{System Architecture for LMM-Empowered Low-Altitude Communications}
\label{sec:architecture}

In this section, as illustrated in Fig.~\ref{fig:1}, the proposed architecture enables the system to select among BS-side, UAV-side, and joint air-ground sensing based on resource availability and task requirements.
All three configurations share a unified processing and inference framework in which task-specific prompts guide the LMM to fuse multimodal information and establish associations between multimodal observations and wireless propagation.

\vspace{-2mm}
\subsection{Overall Framework and Multimodal Information Sources}

The proposed architecture centers on an LMM and comprises three main components, namely, multimodal inputs, LMM inference, and communication applications. 
The system acquires multimodal information according to the sensing configuration and communication task requirements. It integrates wireless-domain context and task instructions into task-specific prompts, which are provided to the LMM alongside inputs from other modalities. A multimodal encoder maps heterogeneous inputs into a shared representation space. Guided by these prompts, a Transformer-based backbone leverages attention mechanisms to capture the relationships among environmental objects, node motion, and wireless propagation. 
The output module then generates predictions to support a range of downstream communication tasks.

The proposed architecture considers four categories of multimodal information.
 1) \textit{Environmental observations} include images, videos, depth maps, point clouds, and radar data acquired by cameras and other sensors deployed at BSs, onboard UAVs, or at both. These observations characterize objects in the propagation environment and their spatial relationships. 2) \textit{Motion information} includes UAV positions, velocities, and planned flight routes, which characterize node mobility and the resulting changes in propagation conditions. 3) \textit{Wireless measurements} include pilot observations, beam probing results, and link quality, which reflect actual communication conditions. 
4) \textit{Textual information} is used to construct task-specific prompts that provide the LMM with wireless-domain priors and scenario-specific context while specifying the prediction targets and output requirements.
For a given communication task, the system can flexibly select a combination of modalities and adopt BS-side, UAV-side, or joint air-ground sensing according to its sensing capabilities.

\vspace{-2mm}
\subsection{BS-Side Sensing Configuration}



As illustrated in Fig.~\ref{fig:1}(a), BS-side sensors continuously monitor the surrounding environment from a fixed viewpoint.
The BS uses these environmental observations, motion information reported by the UAV, and locally acquired wireless measurements as inputs to the LMM.
Depending on the available computing resources and task-specific latency requirements, the BS can perform multimodal fusion and LMM inference locally or offload both operations to an edge server.
In the latter case, the BS transmits the required data or preprocessed features over a terrestrial link, and the edge server performs inference and returns the predictions to the BS.
This configuration leverages ground-based computing and storage resources and facilitates the reuse of information about relatively stable environmental features observed from a fixed viewpoint.
Since the UAV is not required to collect or upload environmental observations or perform LMM inference, this configuration is particularly suitable for UAVs with limited onboard resources.
However, sensor placement and field-of-view constraints limit the BS's ability to observe occluded regions and portions of the flight path ahead of the UAV.

\vspace{-2mm}
\subsection{UAV-Side Sensing Configuration}


As illustrated in Fig.~\ref{fig:1}(b), onboard sensors observe the UAV's surroundings and the area ahead along its flight path from a moving viewpoint.
The UAV associates each environmental observation with its motion information and wireless measurements at the time of acquisition.
Depending on onboard computing capabilities, air-ground link conditions, and task-specific latency requirements, the UAV can perform multimodal fusion and LMM inference locally or offload both operations to the BS or an edge server.
In the latter case, the UAV uploads the required data or preprocessed features to the ground node, which performs fusion and inference and returns the predictions to the UAV.
As the UAV moves, its onboard sensors can acquire additional environmental information beyond the field of view of BS-side sensors, making this configuration particularly suitable for dense urban environments with limited BS sensing coverage.
However, continuous environmental sensing and onboard inference increase the computational workload and energy consumption of the UAV.
Although inference offloading can alleviate the onboard computational burden, it introduces additional transmission overhead and latency over the air-ground link.

\vspace{-2mm}
\subsection{Joint Air-Ground Sensing Configuration}


As illustrated in Fig.~\ref{fig:1}(c), the BS and the UAV observe the propagation environment surrounding the same air-ground link from fixed and moving viewpoints, respectively.
Depending on the communication task requirements, the two nodes selectively exchange observations, preprocessed features, or object-level information, together with the corresponding timestamps and location tags.
For ground-based inference, the UAV uploads its onboard observations to the BS or an edge server.
For onboard inference, the BS transmits the required ground-based observations to the UAV.
The selected inference node fuses environmental observations from both viewpoints with UAV motion information and wireless measurements to perform LMM inference.
For regions visible from both viewpoints, the two sets of observations provide complementary geometric information.
For regions visible to only one node, its observations can compensate for gaps in the sensing coverage of the other node.
This configuration is particularly suitable for complex propagation environments where single-sided sensing provides limited coverage.
However, information sharing and fusion between the two nodes introduce additional communication and computational overhead.

\vspace{-2mm}
\section{Key Enabling Technologies for LMM-Empowered Low-Altitude Communications}

In this section, we systematically examine the five key enabling technologies underlying the proposed architecture, focusing on the challenges they address, their implementation mechanisms, and their potential benefits.

\vspace{-3mm}
\subsection{Multimodal Information Fusion}

Environmental observations, UAV motion information, and wireless measurements differ in sampling rates, data formats, and measurement accuracy, complicating multimodal information fusion. To address these differences, the system can temporally align observations across modalities through timestamp matching and interpolation.
Modality-specific encoders then extract features from the aligned observations and textual inputs, which are subsequently mapped into a shared representation space through adapters.

Guided by wireless propagation knowledge and task-specific prompts, the LMM leverages attention mechanisms to capture the relationships among environmental features, UAV motion states, and wireless measurements, thereby extracting task-relevant propagation information.
Furthermore, the system can mask missing modalities and dynamically adjust the fusion weights of available modalities according to observation quality.
By exploiting complementary information across modalities, the LMM can mitigate the effects of missing data or measurement errors in individual modalities, thereby improving the reliability of propagation predictions.

\vspace{-2mm}
\subsection{Distributed Air-Ground Collaborative Sensing}

The same object may appear different in shape and appearance when viewed from the BS and the UAV, complicating cross-view object matching.
To reduce the overhead of transmitting raw observations, the BS and the UAV can independently extract object appearance and geometric features and estimate object positions and motion states using local computing resources.
Both nodes then use sensor calibration parameters, node poses, and depth information to map their sensing results into a common three-dimensional coordinate system.
Depending on task requirements, the two nodes selectively exchange object-level information, encoded features, or local observations and perform cross-view matching by comparing object features and spatial positions.
For objects visible from both viewpoints, the system fuses position estimates weighted by observation quality and distinguishes reflecting surfaces based on their locations and orientations.
For regions visible from only one viewpoint, the observing node can share its sensing results to compensate for gaps in the other node's coverage.
Local processing and selective information sharing can reduce air-ground communication overhead while improving localization accuracy and extending sensing coverage.

\vspace{-2mm}
\subsection{Wireless Propagation-Aware LMM Enhancement}


Although general-purpose LMMs can identify objects in a scene, visual information alone is often insufficient to determine how these objects affect wireless signal propagation.
During training, field measurements or calibrated ray-tracing simulations can be used to pair spatiotemporally aligned environmental observations, UAV motion information, and wireless measurements with the corresponding propagation parameters.
Using these parameters as supervision signals, the LMM can learn the relationships between multimodal observations and wireless propagation characteristics.
A shared LMM backbone equipped with task-specific adapters trained through parameter-efficient fine-tuning enables the reuse of learned propagation knowledge across communication tasks.


During inference, the system can incorporate wireless propagation knowledge, scenario descriptions, communication configurations, and task requirements into task-specific prompts that specify prediction targets and physical constraints.
The LMM can infer reflection-point locations based on the law of specular reflection and assess the feasibility of candidate reflected paths by accounting for reflecting surface boundaries and path visibility, improving the physical consistency of its predictions.
As the propagation environment changes, the system can update scenario descriptions and provide a few examples, enabling the LMM to adapt to new scenarios through in-context learning while reducing retraining costs.

\vspace{-2mm}
\subsection{Distributed Air-Ground Collaborative Inference}

Running an entire LMM onboard a UAV requires substantial computing and storage resources, whereas uploading raw observations incurs considerable transmission overhead.
To address this tradeoff, the UAV and a ground node can share the computational workload of LMM inference.
The UAV runs the visual encoder locally and uploads compressed visual features along with its motion information to the BS or an edge server.
In joint air-ground sensing, the BS can concurrently extract visual features from its local observations.
Guided by task-specific prompts, the ground node fuses the available visual features, UAV motion information, and wireless measurements, executes the remaining layers of the LMM, and returns the predictions to the UAV.=
The system can dynamically allocate inference tasks according to available computing resources and air-ground link conditions.
For each candidate allocation, the system estimates the end-to-end latency by accounting for onboard computation, feature transmission, ground-based inference, and prediction delivery.
Among the allocations satisfying task-specific accuracy and latency requirements, the system can select one with lower onboard energy consumption.
Both nodes can also cache and reuse environmental features and intermediate results that remain valid, thereby reducing redundant computation and transmission.

\vspace{-2mm}
\subsection{Feedback-Driven Multimodal Information Updating}

UAV and obstacle mobility alters propagation conditions, gradually rendering existing observations outdated.
To balance information freshness and resource overhead, the system can combine periodic and feedback-triggered updates.
The system configures update intervals for UAV motion states, obstacle positions, and link quality according to their respective rates of change while caching and reusing relatively stable features, such as building geometry.
The system derives propagation parameters, such as path delays, from LMM predictions and compares them with estimates obtained from concurrent wireless measurements.
When a discrepancy exceeds a predefined threshold or an environmental change is detected, the system identifies the regions along the affected propagation paths that require additional observations and determines what information to acquire.
In joint air-ground sensing, the system selects either the BS or the UAV to acquire additional observations based on sensing coverage, observation quality, and air-ground link conditions.
The two nodes exchange only new or modified information along with the corresponding timestamps and location tags.
The receiving node updates its local cache for subsequent LMM inference, thereby reducing redundant sensing, transmission, and computation.

\begin{figure*}[t]
    \centering
    \includegraphics[width=\textwidth]
    {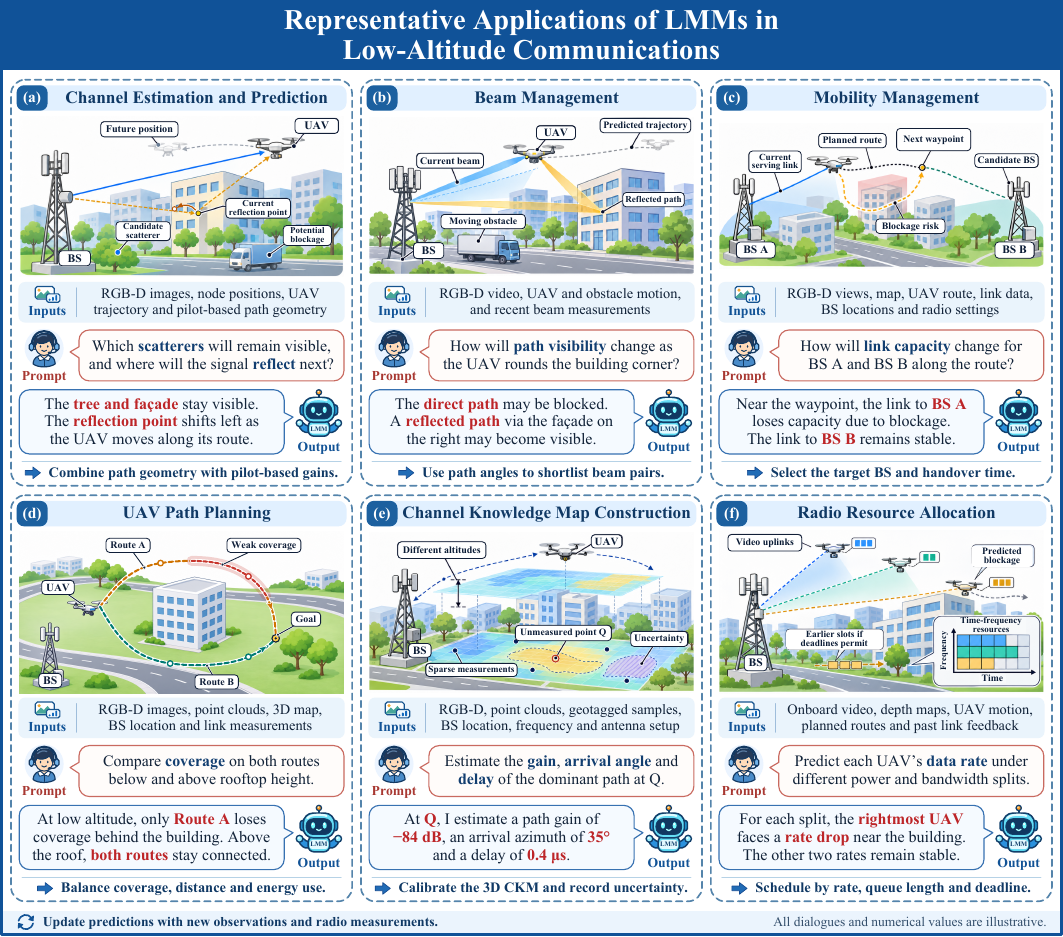}
    \captionsetup{
        justification=raggedright,
        singlelinecheck=false
    }
    \caption{Representative applications of LMM-empowered
    low-altitude communications.}
    \label{fig3}
\end{figure*}

\vspace{-2mm}
\section{Representative Applications of LMMs in Low-Altitude Communications}
\label{sec:applications}

Building on the proposed architecture,  we develop tailored schemes for six representative tasks in low-altitude UAV communications and discuss their potential benefits.
As illustrated in Fig.~\ref{fig3}, the system incorporates wireless propagation knowledge, scenario descriptions, and task requirements into task-specific prompts that guide the LMM to extract task-relevant information from multimodal observations and generate predictions to support estimation, optimization, and decision-making.

\vspace{-2mm}
\subsection{Channel Estimation and Prediction}

Three-dimensional UAV mobility alters the visibility, angles, and delays of air-ground propagation paths. Conventional methods have difficulty accurately capturing these variations from limited pilot observations. The system can first obtain coarse estimates of propagation geometry from pilot observations. Building on these estimates, the LMM exploits semantic information from images to identify candidate scatterers and combines depth maps with node positions to infer reflection-point locations. Guided by the task-specific prompt in Fig.~\ref{fig3}(a), the LMM can leverage the UAV's flight trajectory and successive environmental observations to predict which scatterers will remain visible at the UAV's next position and where the corresponding reflection points will lie.
The system can subsequently derive the angles and delays of candidate paths from the current locations of the nodes and reflection points to reconstruct the current channel. It can also use the UAV's next position and the predicted reflection-point locations to infer future path angles and delays for channel prediction. Incorporating these geometric priors can potentially improve channel estimation and prediction accuracy while reducing pilot overhead.

\vspace{-2mm}
\subsection{Beam Management for Low-Altitude Communications}

Maintaining beam alignment requires continuous adjustment of transmit and receive beam directions as the UAV moves. Conventional beam management relies primarily on beam sweeping and historical measurements, incurring substantial probing overhead while offering limited capability to predict when the current beam pair will fail. The LMM can combine existing beam measurements with images, depth maps, and UAV motion information to predict the UAV's future position, identify candidate scatterers, and estimate the locations and orientations of reflecting surfaces. The task-specific prompt in Fig.~\ref{fig3}(b) guides the LMM in predicting how the visibility of direct and reflected paths will change as the UAV rounds a building corner.

The beam management module derives the angles of departure and arrival of candidate paths from the predicted propagation geometry and uses antenna array configurations and beam codebooks to shortlist transmit-receive beam pairs. If the LMM predicts imminent blockage of the direct path, the system can prioritize probing alternative beams corresponding to viable reflected paths before the current beam pair fails. Compared with extensive beam sweeping, this approach can potentially narrow the beam search space, reduce probing overhead, and improve beam selection and tracking accuracy.

\vspace{-2mm}
\subsection{Mobility Management for Low-Altitude Communications}

As the UAV's horizontal position and altitude change, the BS currently providing the strongest signal may no longer maintain reliable connectivity along subsequent flight segments. Conventional mobility management relies primarily on wireless signal measurements, making it difficult to anticipate whether candidate BSs can continue to meet service requirements. The LMM can combine images, depth maps, environmental maps, and UAV motion information to predict the future positions of the UAV and moving obstacles and identify candidate links at risk of blockage. Guided by the prompt in Fig.~\ref{fig3}(c), the LMM combines these predictions with wireless measurements, BS locations, and communication configurations to predict how the capacities of the UAV's links to BS~A and BS~B will vary along the planned route.

The mobility management module selects the target BS and determines the handover timing based on predicted link capacities, network loads, service requirements, and handover costs. If the current serving link is predicted to experience imminent blockage while another BS can continue to meet service requirements along subsequent flight segments, the system can initiate a handover before blockage occurs. Compared with strategies relying solely on current signal strength, this proactive approach can potentially reduce handover failure rates and communication outage probabilities.

\vspace{-2mm}
\subsection{UAV Path Planning for Low-Altitude Communications}

Two routes of similar length around opposite sides of the same building may differ substantially in network coverage. Estimating link quality solely from the distance between the UAV and the BS fails to capture the effects of building heights and layouts on signal propagation. The LMM can combine RGB-D images, point clouds, three-dimensional environmental maps, and BS locations to identify buildings that may obstruct air-ground links and further incorporate wireless measurements to predict link quality along each flight segment. The task-specific prompt in Fig.~\ref{fig3}(d) guides the LMM in comparing coverage along routes~A and~B at altitudes below and above rooftop height.
For each route, the path planning module computes the total length of flight segments where link quality falls below a specified threshold and weighs it against the additional flight distance incurred by detours. Subject to mission requirements, airspace restrictions, and energy constraints, the system selects waypoints and flight altitudes to potentially reduce the risk of communication outages while limiting the additional flight distance.

\vspace{-2mm}
\subsection{Channel Knowledge Map Construction}

Constructing a three-dimensional channel knowledge map (CKM) for low-altitude UAV communications requires channel information across different locations and flight altitudes. Dense measurements incur substantial overhead, while interpolation based solely on the distances between measurement points and the target location may overlook abrupt variations in channel characteristics across blockage boundaries. The LMM can combine sparse, geotagged wireless measurements with images, depth maps, and point clouds to assess the visibility of direct and reflected paths based on building geometry. For the unmeasured location~$Q$ in Fig.~\ref{fig3}(e), the task-specific prompt guides the LMM in estimating the gain, angle of arrival, and delay of the dominant propagation path given the BS location, operating frequency, and antenna configuration.
The CKM construction module calibrates the predictions against actual measurements, associates the calibrated channel parameters with three-dimensional coordinates, and records the prediction uncertainty at each location. By incorporating information about blockage boundaries and propagation paths, the system can potentially improve CKM accuracy under sparse sampling and reduce the measurement overhead required to achieve a given mapping accuracy.

\vspace{-2mm}
\subsection{Radio Resource Allocation}

When multiple UAVs simultaneously transmit inspection videos, links with comparable instantaneous quality may subsequently support substantially different data rates due to varying blockage conditions along their respective flight routes. Conventional schedulers rely primarily on instantaneous channel states and queue lengths, making it difficult to identify which UAVs would benefit most from earlier transmissions. Guided by the prompt in Fig.~\ref{fig3}(f), the LMM combines onboard videos, depth maps, UAV motion information, planned flight routes, and historical link feedback to predict the achievable uplink rates of individual UAVs over subsequent flight segments under different transmit power and bandwidth allocations.
The BS scheduler allocates transmit power, spectrum, and time slots based on predicted data rates, queue lengths, and service deadlines. While meeting all service deadlines, the scheduler can assign earlier time slots to UAVs approaching regions of blockage. Transmitting part of the data before blockage occurs can potentially alleviate queue buildup, reduce service latency, and improve spectral efficiency.

\begin{figure*}[t]
    \centering
    \includegraphics[width=0.95\textwidth]
    {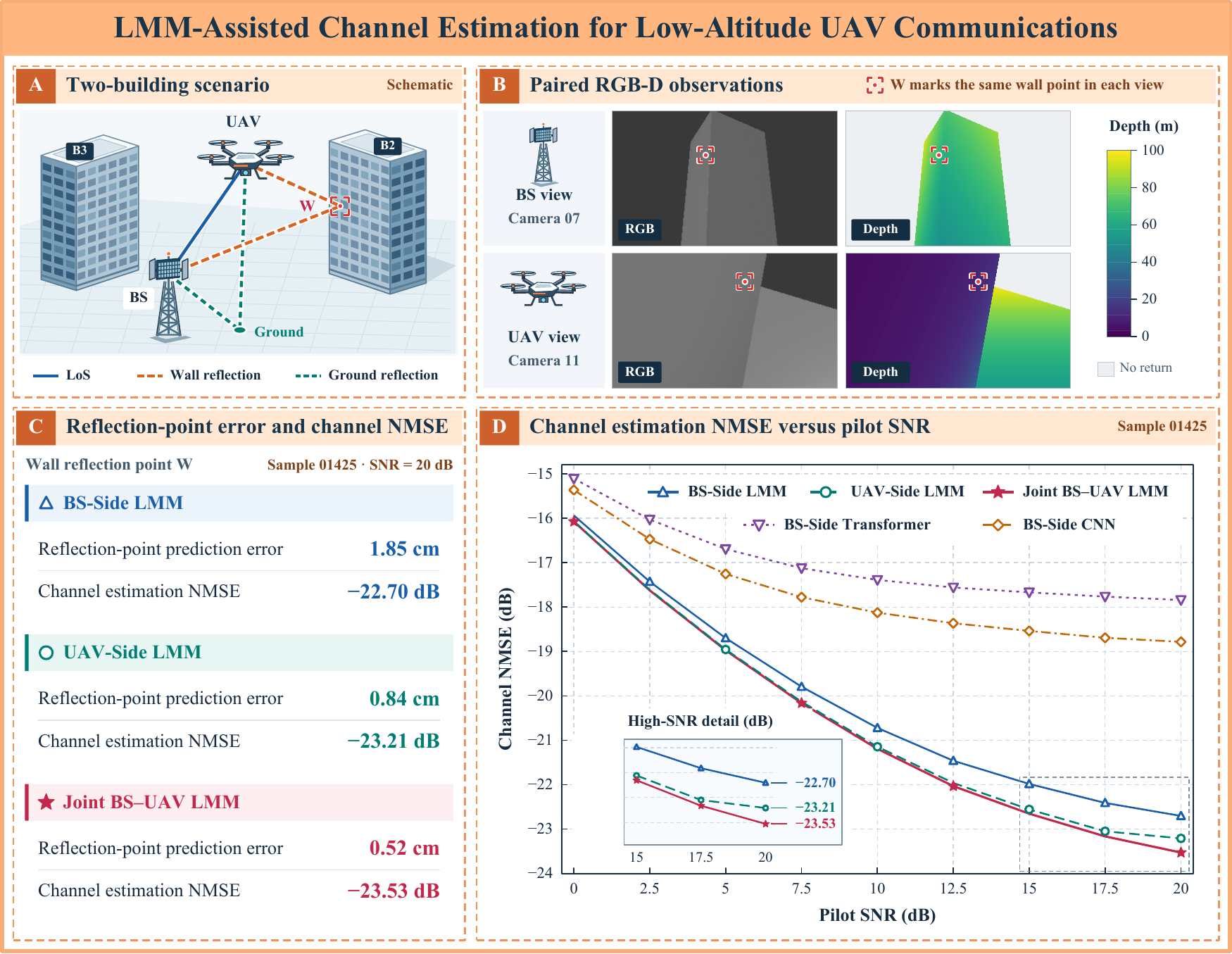}
    \captionsetup{
        justification=raggedright,
        singlelinecheck=false
    }
    \caption{Simulation scenario and performance comparison of
    LMM-assisted channel estimation under different sensing
    configurations for low-altitude UAV communications.}
    \label{fig:channel_estimation_case}
\end{figure*}

\vspace{-2mm}
\section{Case Study and Performance Evaluation}
\label{sec:case_study}



We evaluate the proposed LMM-empowered architecture by comparing channel estimation accuracy under BS-side, UAV-side, and joint air-ground sensing in low-altitude UAV communications. In the two-building scenario shown in Fig.~\ref{fig:channel_estimation_case}(A), the UAV receives the signal via the LoS path and reflections from the wall of building~B2 and the ground. We adopt selected simulation parameters from~\cite{wan2026seeingchannelpositionattitudeaware}. At 28~GHz, the BS and UAV use $4\times8$ and $2\times2$ antenna arrays, respectively, with half-wavelength element spacing. Of the 12 subcarriers spaced 30~kHz apart, six carry pilots over eight orthogonal frequency-division multiplexing (OFDM) symbols. In Fig.~\ref{fig:channel_estimation_case}(B), the BS and UAV views provide complementary geometric constraints for localizing wall reflection point~$W$ in three dimensions. The system uses depth observations to refine the LMM's reflection-point predictions and pilot measurements to verify candidate paths and estimate their complex gains for channel reconstruction.
Fig.~\ref{fig:channel_estimation_case}(C) compares the localization error for~$W$ and the normalized mean square error (NMSE) of the channel estimates across the three sensing configurations. For the same UAV position, Fig.~\ref{fig:channel_estimation_case}(D) plots the channel NMSE versus the pilot signal-to-noise ratio (SNR). NMSE decreases with increasing SNR for all schemes. Joint air-ground sensing achieves the lowest NMSE at every tested SNR, with larger gains over both single-sided configurations at higher SNRs. All three LMM-based schemes outperform the BS-side convolutional neural network (CNN) and Transformer baselines. These results suggest that propagation geometry inferred by LMMs from multimodal observations can improve channel reconstruction accuracy.

\vspace{-3mm}

\section{Challenges, Future Research Directions, and Recommendations}

In this section, we identify four major challenges in deploying and using LMMs for low-altitude UAV communications. Specifically, we examine their underlying causes from four perspectives: consistency, reliability, generalizability, and deployment feasibility. We further analyze their impact on communication performance and discuss potential solutions and future research directions.

\vspace{-2mm}
\subsection{Spatiotemporal Consistency of Air-Ground Multimodal Observations}

At high UAV speeds, timing offsets between onboard images and position records can impair object localization.
Joint sensing may degrade channel estimation if the LMM mistakes distinct building facades for the same reflecting surface.
We recommend comparing channel estimation errors across the three sensing configurations while varying UAV speed, timing offsets, and positioning errors.
The results could establish a confidence threshold for cross-view matching, below which only the more reliable view is used.

\vspace{-2mm}
\subsection{Reliability and Physical Consistency of LMM Predictions}

A reflected path may be blocked even when the predicted reflection point lies within the surface boundaries and the path obeys the law of specular reflection.
Relying on this path risks beam misalignment, but exhaustive probing is costly.
Limited pilot and beam measurements could help calibrate LMM predictions of path availability.
We recommend prioritizing paths whose uncertain availability could affect beam selection and comparing misalignment rates under equal probing budgets.

\vspace{-2mm}
\subsection{Generalization of LMMs Under Data Scarcity}

Ground-truth data on reflection-point locations and multipath parameters are scarce, and simulation-trained LMMs may generalize poorly to real environments.
Fine-tuning a shared LMM for one task may degrade performance on others.
Benchmarks should combine measurements and simulations while keeping training and test environments distinct.
We recommend comparing the field data requirements of few-shot in-context learning and parameter-efficient fine-tuning for the same target accuracy in new environments.
Evaluations should track post-adaptation performance on existing tasks.

\vspace{-2mm}
\subsection{Inference Latency and Resource Overhead of LMM Deployment}

LMM-assisted channel estimation can improve accuracy at the cost of higher inference latency and memory usage~\cite{kim2025lmmce}.
With inference offloading, link conditions may change during transmission and queuing, invalidating predictions.
In hierarchical air-ground collaborative inference, an LMM could update propagation geometry priors as needed, while a lightweight module uses these priors and the latest pilot observations for rapid channel estimation.
Evaluations should compare estimation error, end-to-end latency, and onboard energy consumption across UAV speeds.

\section{Conclusion}

This paper has presented a unified framework for LMM-empowered low-altitude UAV communications encompassing BS-side, UAV-side, and joint air-ground sensing. Specifically, we examined five enabling technologies and six representative applications, illustrating how LMMs exploit complementary observations from fixed BSs and moving UAVs to characterize radio propagation and predict link states. We compared the three sensing configurations in a channel estimation case study. Joint air-ground sensing achieved the lowest average NMSE across all tested pilot SNRs, with greater gains at high SNRs. Finally, we discussed four challenges concerning consistency, reliability, generalizability, and deployment feasibility. In summary, by highlighting the benefits and limitations of different sensing configurations, this paper provides guidance for future research and system design in LMM-empowered low-altitude UAV communications.

\bibliography{Magazine261224}
\bibliographystyle{IEEEtran}

\end{document}